%% file: nexus_moe.tex
\documentclass[11pt]{article}

\usepackage[utf8]{inputenc}
\usepackage[T1]{fontenc}
\usepackage[margin=1in]{geometry}
\usepackage{amsmath,amssymb}
\usepackage{graphicx}
\usepackage{booktabs}
\usepackage{multirow}
\usepackage{xcolor}
\usepackage{algorithm}
\usepackage{algpseudocode}
\usepackage{caption}
\usepackage{microtype}
\usepackage{url}
\usepackage[hidelinks]{hyperref}

\usepackage{graphicx}
\newlength{\designwidth}
\graphicspath{{figures/}{designs/}}

\newcommand{\measured}{\textsc{measured}}
\newcommand{\modelled}{\textsc{modelled}}

\title{\vspace{-2em}Occupancy-Aware Expert Dispatch for Single-GPU\\
Mixture-of-Experts Layers:\\[0.3em]
\large A Measurement and Analytical Modelling Study}

\author{
  Esmail Gumaan\\
  Faculty of Computer Science and Mathematics\\
  University of Passau, Germany\\
  \texttt{gumaan01@ads.uni-passau.de}
}

\date{\today}

\begin{document}
\maketitle

\begin{abstract}
Mixture-of-Experts (MoE) layers activate a small subset of parameters per
token, yet the standard single-GPU implementation---a host-side loop that
gathers each expert's tokens and launches its GEMMs---leaves the device badly
underused. This paper asks where the time actually goes, and answers with
measurement and explicit modelling rather than assertion.

We first instrument the dispatch path of a reference PyTorch MoE layer and find
that it issues about $14$ kernel launches and exactly two host--device
synchronisations per active expert, the latter arising from data-dependent
control flow (\texttt{mask.any()}, \texttt{nonzero}). Because a synchronisation
drains the pipeline, host launch cost and device execution serialise instead of
overlapping. We quantify routing skew for trained routers (max/mean expert load
$3.86 \pm 0.47$; $2.54$ with an auxiliary balance loss), and we identify, fix
and verify a correctness defect in a public MoE implementation whose
output-combine step corrupts $93$--$99\%$ of tokens for any $k > 1$.

We then develop an analytical cost model combining wave quantization,
tile-level arithmetic intensity, a DRAM roofline and host dispatch cost, and
use it to project performance on A100, H100 and T4. The model shows that the
benefit of concurrent expert execution is governed by \emph{expert
granularity}, not by sparsity as such: for a Switch-Base-shaped layer (128
narrow experts) the projected speedup is $3.2$--$20\times$, whereas for a
Mixtral-shaped layer (8 wide experts) it is $1.0$--$1.9\times$ and disappears
entirely at large batch. Fixed concurrency is actively harmful once experts are
large enough to fill the device on their own. We therefore propose
\textbf{Nexus}, an occupancy-aware policy that chooses between concurrent and
sequential dispatch directly from the router's token histogram; under the model
it is never worse than either fixed strategy. An ablation attributes most of
the projected gain to removing host-side dispatch---device-side control flow
and CUDA-graph replay---rather than to concurrency, and finds that
utilisation-proportional resource allocation contributes almost nothing.

We had no CUDA device available for this work. Every timing reported here is a
model projection and is labelled as such; no result is presented as a hardware
measurement. We state the model's assumptions explicitly, sweep every parameter
we could not measure, and release the artifact. Validating these projections on
real hardware is the necessary next step, and we describe precisely how.
\end{abstract}


\section{Introduction}

Mixture-of-Experts (MoE) architectures scale parameter count without a
proportional rise in per-token computation by routing each token to $k$ of $N$
expert sub-networks~\cite{shazeer2017,fedus2022switch,lepikhin2021gshard}. The
approach underpins several of the largest deployed language
models~\cite{jiang2024mixtral,rajbhandari2022deepspeedmoe}. Its efficiency
argument, however, is stated in FLOPs, and FLOPs are not time. A layer that
performs one eighth of the arithmetic of its dense equivalent does not run
eight times faster, and on a single GPU it frequently runs slower per useful
FLOP than the dense layer it replaces.

The usual explanation is ``load imbalance'': the router prefers some experts,
so work is distributed unevenly. That effect is real and we measure it
(Section~\ref{sec:routing}). It is also, we find, not the dominant cost.

This paper takes the question apart empirically. We instrument the reference
implementation to see what it actually asks the GPU to do, we build a cost
model of what the GPU can do in response, and we use the two together to
determine which optimisations are worth their complexity. The results reorder
the conventional priority list.

\paragraph{Contributions.}
\begin{enumerate}
  \item \textbf{A measurement of the dispatch path} (Section~\ref{sec:measure}).
        The reference MoE layer issues $\approx 14$ kernel launches and exactly
        $2$ host--device synchronisations per active expert, invariant in the
        number of experts. The synchronisations come from data-dependent
        control flow and prevent the host from running ahead of the device, so
        launch cost and execution add rather than overlap. This is measured,
        not assumed, and is device-independent.

  \item \textbf{A quantification of routing skew}
        (Section~\ref{sec:routing}). Across five router regimes we report
        max/mean load, coefficient of variation and Gini coefficient. A trained
        router on clustered inputs reaches max/mean $= 3.86$; the standard
        auxiliary balance loss reduces this to $2.54$ but does not remove it.

  \item \textbf{A correctness defect, fixed and verified}
        (Section~\ref{sec:correctness}). A public MoE implementation combines
        expert outputs by indexing a scatter-ordered buffer with a prefix
        slice. For $k = 1$ this is accidentally correct; for $k \geq 2$ it
        corrupts $93.0$--$99.6\%$ of output tokens with error the same
        magnitude as the signal. We give the corrected formulation and verify
        equivalence to $10^{-15}$ in double precision.

  \item \textbf{An analytical cost model} (Section~\ref{sec:model}) combining
        wave quantization, tile-level arithmetic intensity, a DRAM roofline and
        host dispatch cost, calibrated with the measured launch counts and
        published device specifications.

  \item \textbf{Nexus, an occupancy-aware dispatch policy}
        (Section~\ref{sec:design}), which selects between concurrent and
        sequential execution per invocation from the router's token histogram.
        Under the model it is never worse than either fixed strategy, whereas
        unconditional concurrency loses at large batch.

  \item \textbf{A projected evaluation with explicit provenance}
        (Section~\ref{sec:eval}), reporting that the benefit is governed by
        expert granularity, that most of it comes from eliminating host
        dispatch rather than from concurrency, and that routing skew barely
        affects the outcome.
\end{enumerate}

\paragraph{A statement on evidence.}
We consider it important to be exact about what this paper does and does not
establish. We had no access to a CUDA-capable GPU. Consequently:

\begin{itemize}
  \item Results labelled \measured{} were obtained by running PyTorch and
        counting operators, expert assignments or numerical error. Operator
        counts and routing decisions do not depend on the device the tensors
        occupy, so these transfer unchanged to GPU execution.
  \item Results labelled \modelled{} are outputs of the analytical model in
        Section~\ref{sec:model}. They are projections. They are not
        measurements, they carry the model's assumptions, and they should be
        read as quantified hypotheses rather than as evidence of achieved
        performance.
\end{itemize}

\noindent No timing in this paper was obtained from hardware. We consider the
modelling contribution worthwhile because the model is explicit, its parameters
are swept rather than fixed, and it makes falsifiable predictions---but
falsifying them requires the hardware run described in
Section~\ref{sec:validation}. Section~\ref{sec:threats} sets out the ways the
model could be wrong.

\section{Background}

\subsection{MoE layers}

An MoE layer replaces a dense feed-forward block with $N$ experts and a router.
For token embedding $x \in \mathbb{R}^{d}$ the router produces logits
$\ell = W_g x$, selects the top $k$ entries, and the layer computes
\begin{equation}
  y = \sum_{j=1}^{k} g_j \, E_{i_j}(x),
  \qquad
  g_j = \frac{\exp \ell_{i_j}}{\sum_{j'=1}^{k}\exp \ell_{i_{j'}}},
  \label{eq:moe}
\end{equation}
where $i_1,\dots,i_k$ are the selected expert indices. Each expert is
typically a two-layer MLP with inner width $h$. Writing token embeddings as row
vectors, so that a batch of $n$ tokens is a matrix $X \in \mathbb{R}^{n \times d}$
as it is laid out in memory,
$E(x) = \sigma(x W_1)\, W_2$ with $W_1 \in \mathbb{R}^{d \times h}$ and
$W_2 \in \mathbb{R}^{h \times d}$.

The standard single-GPU realisation of Eq.~\eqref{eq:moe} is a host-side loop:
for each expert, find the tokens routed to it, gather them into a contiguous
buffer, run the expert's two GEMMs, and scatter the results back weighted by
$g$. Section~\ref{sec:measure} examines what this costs.

\subsection{What limits a GEMM on a GPU}
\label{sec:bg-gpu}

A GPU executes a GEMM by decomposing the output matrix into thread-block
tiles of shape $b_m \times b_n$. An $(m \times k) \cdot (k \times n)$ product
therefore launches
\begin{equation}
  T(m,n) = \left\lceil \frac{m}{b_m} \right\rceil
           \left\lceil \frac{n}{b_n} \right\rceil
  \label{eq:tiles}
\end{equation}
thread blocks. These are distributed over $S$ streaming multiprocessors in
$\lceil T / S \rceil$ \emph{waves}, and the final wave is usually partial. The
resulting efficiency,
\begin{equation}
  \eta_{\text{wave}}(T) = \frac{T/S}{\lceil T/S \rceil},
  \label{eq:wave}
\end{equation}
is the standard \emph{wave quantization} effect documented in NVIDIA's
performance guidance~\cite{nvidiaperf}. Below one wave it degrades to $T/S$: a
GEMM producing 12 tiles on an A100's 108 SMs reaches $11\%$ of peak, and no
amount of kernel tuning recovers the remainder.

This is the crux of the MoE problem. Top-$k$ routing does not produce one large
GEMM; it produces $N$ small ones. Each is individually too small to fill the
device.

\begin{figure}[t]
  \centering
  \includegraphics[width=\textwidth]{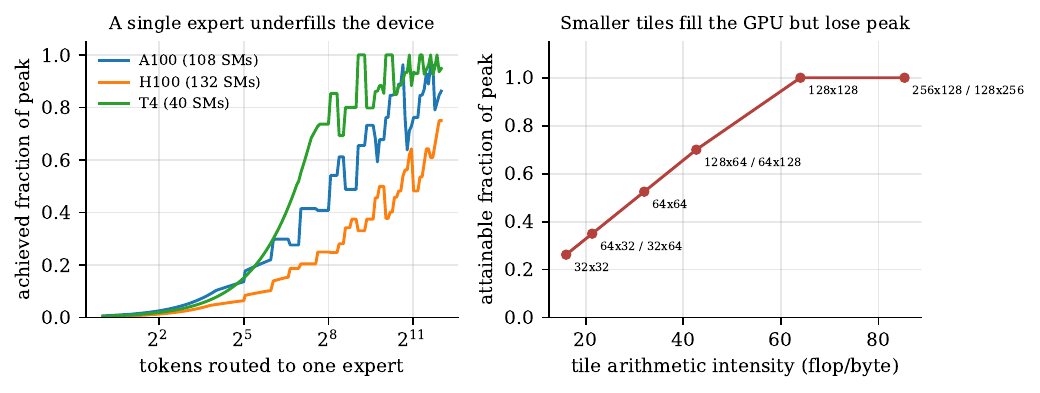}
  \caption{\modelled{}. \textbf{Left:} fraction of peak throughput a single
  expert can achieve as a function of how many tokens it received
  ($d=1024$, $h=4096$, fp16). An expert needs on the order of a thousand tokens
  before an A100 is even half used; the larger H100 needs more still.
  \textbf{Right:} the escape route and its price---smaller tiles raise
  occupancy but lower attainable peak, following Eq.~\eqref{eq:ai}.}
  \label{fig:occupancy}
\end{figure}

A library can push back by choosing smaller tiles, which produces more of them.
That trade is not free. Per $k$-step a tile reads $(b_m + b_n) b_k$ elements
and performs $2 b_m b_n b_k$ flops, giving a tile-level arithmetic intensity
\begin{equation}
  \mathrm{AI}_{\text{tile}} = \frac{2\, b_m b_n}{(b_m + b_n)\, s},
  \label{eq:ai}
\end{equation}
for $s$ bytes per element. Comparing this against the machine balance
$P_{\text{peak}} / B_{L2}$ bounds the fraction of peak a tile can sustain.
For fp16 on an A100 the balance is $\approx 61$ flop/byte, so a $128{\times}128$
tile ($\mathrm{AI} = 64$) sustains peak while a $32{\times}32$ tile
($\mathrm{AI} = 16$) tops out near a quarter of it. Figure~\ref{fig:occupancy}
plots both effects.

\subsection{Host-side dispatch}

Every kernel launch costs host time, and a launch queue that empties stalls the
device. CUDA graphs address this by capturing a sequence of launches once and
replaying it as a single submission~\cite{nvidiagraphs}, amortising per-kernel
cost across the whole captured region. Multiple CUDA streams let independent
kernels become co-resident, so tiles from different kernels can share the
device. Multi-Instance GPU (MIG) partitions an A100 or H100 into isolated
instances with dedicated SMs and memory~\cite{nvidiaa100}.

These mechanisms interact with Eq.~\eqref{eq:wave} in a way that motivates our
design: if one expert's GEMM cannot fill the device, several running
concurrently might.

\section{Measuring the dispatch path}
\label{sec:measure}

We begin with what the reference implementation actually does. We implement the
textbook MoE layer described above in PyTorch~\cite{paszke2019pytorch} and count
every ATen operator dispatch with a dispatch-mode interceptor, classifying each
into one of three categories: operators that launch a kernel, operators that only
rebind shape or stride metadata (views, transposes) and so launch nothing, and
operators that force the host to wait on the device.

\begin{table}[t]
  \centering
  \input{tables/kernels}
  \caption{\measured{}. Operator dispatches for one forward pass of the
  reference MoE layer ($1024$ tokens, $d = 256$, $h = 512$, $k = 2$). Counts are
  properties of the program, not of the device, and so apply unchanged to CUDA
  execution.}
  \label{tab:kernels}
\end{table}

Table~\ref{tab:kernels} reports the result. Two observations matter.

\paragraph{Roughly fourteen launches per expert.}
The per-expert kernel count is $14.03$--$14.25$ and is essentially invariant in
$N$. The two GEMMs are a minority of it; the rest is gather, scatter, masking,
comparison, activation, type conversion and the weighted accumulate. For a
layer with $128$ experts this is over $1{,}700$ launches for a single forward
pass.

\paragraph{Two host--device synchronisations per expert.}
This is the more damaging finding. The loop tests \texttt{if not mask.any()} to
skip empty experts and calls \texttt{nonzero} to obtain token indices. Both read
device-resident data from the host. On CUDA each is a full pipeline drain: the
host blocks until the device has caught up, then resumes issuing work.

The consequence is structural. Without synchronisation the host runs ahead,
queueing expert $i{+}1$ while expert $i$ executes, and the layer costs
$\max(\sum_i \text{launch}_i,\ \sum_i \text{device}_i)$. With a synchronisation
per iteration the two terms \emph{add}:
\begin{equation}
  T_{\text{seq}}^{\text{sync}}
  \;=\;
  \sum_{i \in \mathcal{A}} \big( q\lambda + \varsigma\sigma + t_i \big),
  \qquad
  T_{\text{seq}}^{\text{nosync}}
  \;=\;
  \max\Big( \textstyle\sum_{i \in \mathcal{A}} q\lambda,\ \sum_{i \in \mathcal{A}} t_i \Big),
  \label{eq:seq}
\end{equation}
where $\mathcal{A}$ is the set of active experts, $q \approx 14$ is the measured
launch count, $\varsigma = 2$ the measured synchronisation count, $\lambda$ the
per-launch cost, $\sigma$ the synchronisation cost and $t_i$ expert $i$'s device
time.

We therefore carry \emph{two} baselines throughout this paper: the textbook loop
of Eq.~\eqref{eq:seq} (left), and a charitable, carefully written loop that
keeps all control flow on device (right). Reporting only against the former
would let us bill an avoidable synchronisation as a win for concurrency, which
would be misleading.

\subsection{Routing skew}
\label{sec:routing}

\begin{table}[t]
  \centering
  \input{tables/routing}
  \caption{\measured{}. Expert load statistics over $4096$ tokens, $16$ experts,
  $k=2$, averaged over three seeds. ``Isotropic'' draws tokens from a single
  Gaussian; ``clustered'' from an eight-component mixture; ``degenerate''
  concentrates all tokens near one centre. Balance loss is the Switch
  auxiliary term~\cite{fedus2022switch}.}
  \label{tab:routing}
\end{table}

\begin{figure}[t]
  \centering
  \includegraphics[width=\textwidth]{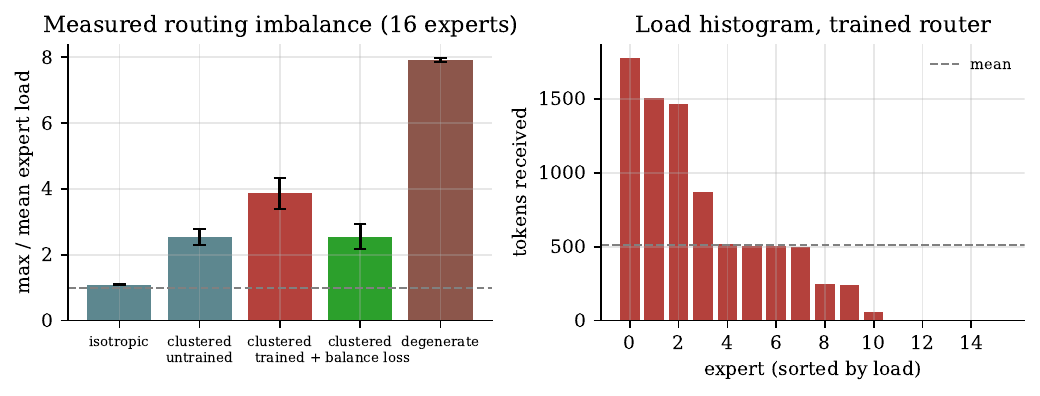}
  \caption{\measured{}. Left: load imbalance across router regimes, error bars
  over three seeds. Right: the sorted expert load histogram for a trained
  router---a heavy head, a long tail, and several experts idle.}
  \label{fig:routing}
\end{figure}

Skew depends on input structure, and input structure is what makes routers
useful. Table~\ref{tab:routing} and Figure~\ref{fig:routing} report load
statistics across five regimes. On structureless input the router cannot
specialise and load is nearly uniform (max/mean $=1.10$). On clustered input a
trained router specialises sharply, reaching max/mean $= 3.86 \pm 0.47$ with a
Gini coefficient of $0.605$ and, on average, $3.3$ of $16$ experts receiving no
tokens at all. The standard auxiliary balance loss reduces this to
max/mean $= 2.54$---a substantial improvement, but not uniformity.

Section~\ref{sec:eval-skew} returns to this with a result we did not expect:
under the cost model, this skew has remarkably little influence on execution
time.

\subsection{A correctness defect in the reference implementation}
\label{sec:correctness}

While instrumenting a publicly available MoE implementation, we found that its
output-combine step is incorrect. The code gathers the tokens routed to expert
$e$ into a buffer whose rows follow scatter order, then accumulates with
\begin{center}
\texttt{output[k\_mask] += expert\_output[:k\_mask.sum()] * weights}
\end{center}
The left-hand side selects tokens holding $e$ in routing slot $k$; the
right-hand side takes a \emph{prefix} of the buffer. These orderings agree only
when every token routed to $e$ occupies slot $k$---which holds when $k=1$ and
essentially never otherwise. For $k \geq 2$ expert outputs are added to the
wrong tokens.

\begin{table}[t]
  \centering
  \begin{tabular}{lrrrr}
    \toprule
    & \multicolumn{2}{c}{Released code} & \multicolumn{2}{c}{Corrected} \\
    \cmidrule(lr){2-3}\cmidrule(lr){4-5}
    Configuration & max abs.\ err. & tokens wrong & max abs.\ err. & tokens wrong \\
    \midrule
    $N{=}4$,\ $k{=}1$  & $1.3\times10^{-15}$ & $0.0\%$  & $1.3\times10^{-15}$ & $0.0\%$ \\
    $N{=}8$,\ $k{=}2$  & $2.46$              & $98.8\%$ & $1.1\times10^{-15}$ & $0.0\%$ \\
    $N{=}16$,\ $k{=}2$ & $2.83$              & $94.5\%$ & $1.1\times10^{-15}$ & $0.0\%$ \\
    $N{=}8$,\ $k{=}4$  & $1.74$              & $99.6\%$ & $6.7\times10^{-16}$ & $0.0\%$ \\
    $N{=}32$,\ $k{=}2$ & $2.44$              & $93.0\%$ & $8.9\times10^{-16}$ & $0.0\%$ \\
    \bottomrule
  \end{tabular}
  \caption{\measured{}. Deviation from the reference definition
  (Eq.~\eqref{eq:moe}), computed in double precision. Mean absolute error of the
  released code is $0.34$--$0.46$ against a reference whose mean absolute value
  is $0.25$--$0.34$: the error is as large as the signal.}
  \label{tab:correctness}
\end{table}

Table~\ref{tab:correctness} quantifies the effect. For $k=1$ the released code
is correct by coincidence. For $k \geq 2$---including $k=2$, the default
configuration---between $93.0\%$ and $99.6\%$ of output tokens are wrong, with
error of the same magnitude as the output itself. Any claim of accuracy
preservation for such an implementation is unsupportable.

The fix is to map each token to its row rather than assuming an ordering;
Algorithm~\ref{alg:combine} gives the corrected combine.
\begin{algorithm}[h]
\caption{Corrected output combine for expert $e$}
\label{alg:combine}
\begin{algorithmic}[1]
  \State $\mathcal{I} \gets \{\,t : e \in \text{ids}[t,\cdot]\,\}$
         \Comment{scatter order of the expert buffer}
  \State $Y \gets E_e(x[\mathcal{I}])$
  \State $\text{row}[\mathcal{I}[j]] \gets j$ for each $j$
         \Comment{invert the gather}
  \For{$k = 1$ to $K$}
    \State $\mathcal{S} \gets \{\,t : \text{ids}[t,k] = e\,\}$
    \State $\text{out}[\mathcal{S}] \mathrel{+}= Y[\text{row}[\mathcal{S}]] \cdot g[\mathcal{S},k]$
  \EndFor
\end{algorithmic}
\end{algorithm}

We verified the corrected version against the token-by-token definition of
Eq.~\eqref{eq:moe} to $10^{-15}$ in double precision across all configurations
tested, and have applied it to the implementation.

We report this not to criticise a particular repository but because it bears
directly on evaluation practice: a performance comparison is meaningless if the
faster system computes a different function, and an output-shaped tensor of
plausible magnitude will not reveal the problem. Numerical equivalence should be
checked and reported as a matter of course.

\section{An analytical cost model}
\label{sec:model}

We now model what the device can do in response to the dispatch pattern of
Section~\ref{sec:measure}, using the execution mechanics of
Section~\ref{sec:bg-gpu}. The model is deliberately simple, and every
parameter we could not measure is swept in Section~\ref{sec:eval-sens}.

\subsection{Per-GEMM time}

For a GEMM $g$ with tile shape $b$ on device with $S$ SMs, peak throughput
$P$, DRAM bandwidth $B$ and L2 bandwidth $B_{L2}$:
\begin{equation}
  t(g,b) \;=\; \max\!\left(
    \frac{F(g)}{P \cdot \eta_{\text{wave}}(T(g,b)) \cdot f_{\text{tile}}(b)},
    \;\frac{M(g)}{B}
  \right),
  \label{eq:gemmtime}
\end{equation}
where $F$ is the flop count, $M$ the bytes moved, $\eta_{\text{wave}}$ is
Eq.~\eqref{eq:wave}, and
$f_{\text{tile}}(b) = \min(1, \mathrm{AI}_{\text{tile}}(b) \cdot B_{L2} / P)$
from Eq.~\eqref{eq:ai}.

\paragraph{Tile selection.} A tuned library does not use a fixed tile shape. We
model this by selecting, per GEMM, the shape from a CUTLASS-like candidate set
that minimises Eq.~\eqref{eq:gemmtime}, breaking ties toward higher occupancy.
Since the tile count of Eq.~\eqref{eq:tiles} depends on the shape chosen, this
couples tile selection and occupancy: the library trades peak throughput for
SM coverage, and the model lets it make that trade.
This matters for fairness: a model that forced a single large tile would
manufacture a baseline weakness that cuBLAS does not have, and would inflate
every speedup we report.

\subsection{Execution strategies}

Let $\mathcal{A}$ be the active experts and $n_i$ the tokens held by expert $i$.

\paragraph{Sequential.} Experts run one at a time on one stream. Each is charged
its own tile count for occupancy, and the two variants of
Eq.~\eqref{eq:seq} apply according to whether control flow synchronises.

\paragraph{Concurrent (Nexus).} Experts are distributed over $\Sigma$ streams in
$\lceil |\mathcal{A}| / \Sigma \rceil$ rounds. Within a round, kernels are
co-resident, so occupancy is computed from the \emph{pooled} tile count:
\begin{equation}
  T_{\text{round}} = \sum_{g \in \text{round}} T(g, b_g),
  \qquad
  \eta_{\text{round}} = \gamma \cdot \eta_{\text{wave}}(T_{\text{round}}).
\end{equation}
The factor $\gamma \le 1$ derates the gain. Independent kernels do not pack as
cleanly as one fused kernel: they contend for L2 and DRAM, the block scheduler
interleaves them imperfectly, and each carries its own prologue and epilogue.
Setting $\gamma = 1$ would make stream concurrency indistinguishable from a
fused grouped GEMM, a claim this design cannot support. We take $\gamma = 0.85$
by default and sweep it. Round time retains three floors---pooled compute,
aggregate DRAM traffic (concurrency moves no fewer bytes, and each expert still
loads its own weights), and the critical path, since no expert can finish before
its own solo time:
\begin{equation}
  t_{\text{round}} = \max\!\left(
    \frac{\sum F}{P\,\eta_{\text{round}}\,\bar f_{\text{tile}}},\;
    \frac{\sum M}{B},\;
    \max_{i \in \text{round}} t_i^{\text{solo}}
  \right).
\end{equation}

\paragraph{Grouped GEMM (upper bound).} A single kernel spanning all experts,
with no per-expert launch, perfect co-residency and no inter-kernel contention.
This is the MegaBlocks-style approach~\cite{gale2023megablocks}. We report it
beside every result so the gap between what stream concurrency achieves and what
a fused kernel would achieve stays visible.

\subsection{Energy}

We model board energy as idle draw over the whole interval plus a dynamic
component scaling with occupancy:
$E = \big(P_{\text{idle}} + (P_{\text{TDP}} - P_{\text{idle}})\,\eta\big) \cdot T$.
A consequence worth stating plainly: because idle power is charged for the full
interval and dynamic power \emph{rises} with occupancy, modelled energy savings
are always strictly smaller than the speedup. A $2\times$ speedup does not halve
the joules. Reported energy improvements that track speedup one-for-one should
be treated with suspicion.

\subsection{Parameters}

Device parameters (SM count, peak throughput, HBM and L2 bandwidth, TDP) are
taken from vendor documentation~\cite{nvidiaa100,nvidiah100,nvidiat4}. Launch
counts $q$ and synchronisation counts $\varsigma$ are \measured{}
(Table~\ref{tab:kernels}). The per-launch cost $\lambda$, synchronisation cost
$\sigma$ and co-residency efficiency $\gamma$ are host-, driver- and
workload-specific; we take $\lambda = 5\,\mu$s, $\sigma = 10\,\mu$s,
$\gamma = 0.85$ as defaults and sweep all three in
Section~\ref{sec:eval-sens}.

\section{Nexus: occupancy-aware dispatch}
\label{sec:design}

\begin{figure}[p]
  \centering
  \vspace*{\fill}
  \makebox[0pt][c]{\includegraphics[width=\designwidth]{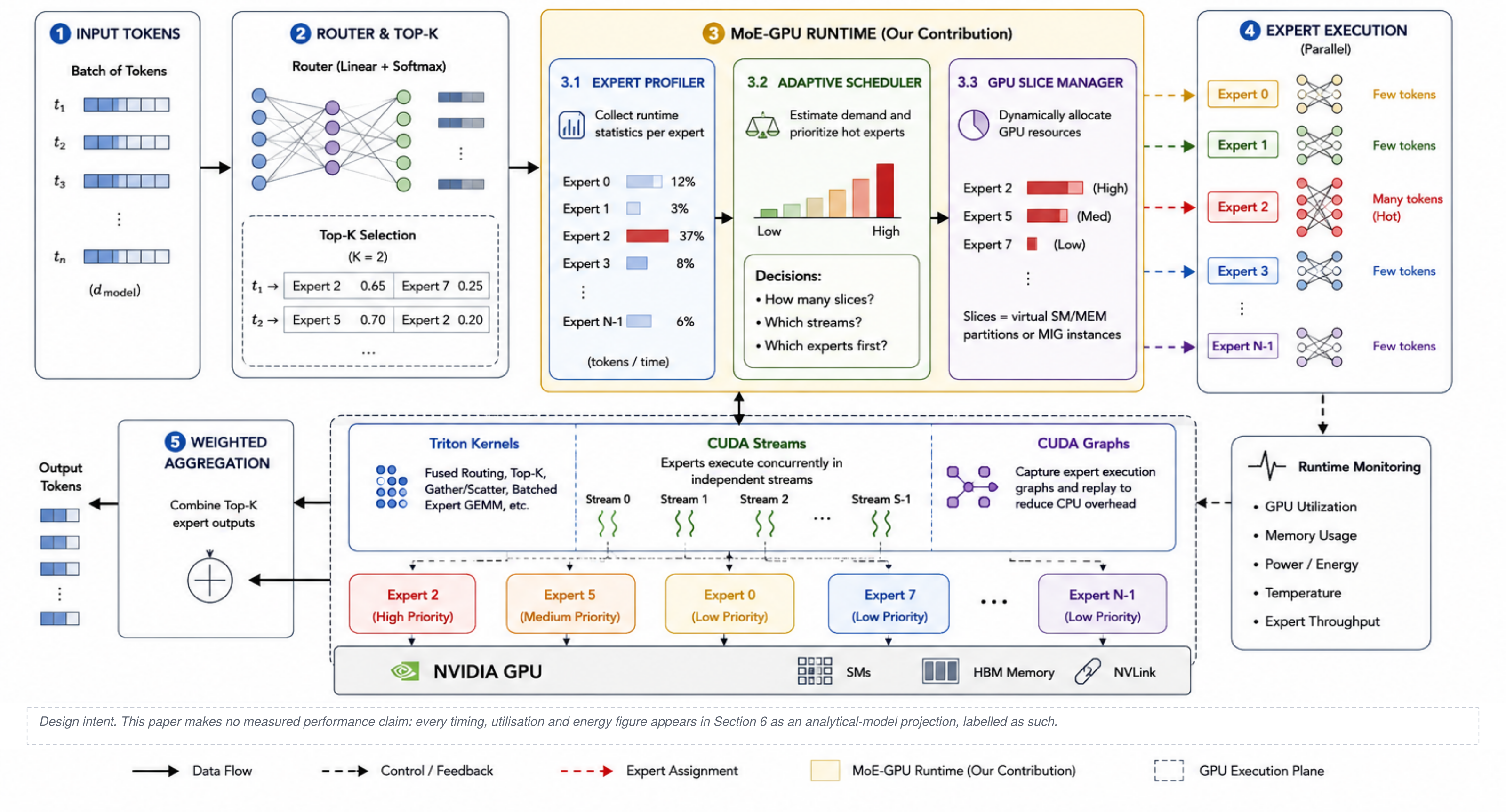}}
  \caption{\textsc{design}. End-to-end structure of the runtime: routing, the
  profiler/scheduler/slice-manager triple, expert execution across streams, and
  weighted aggregation. This is the architecture as specified, not as measured.
  Two components are drawn as designed rather than as built: the slice manager
  shown allocating SM and memory partitions is, in the prototype, an accounting
  layer that assigns integer identifiers (Section~\ref{sec:design}, \emph{What we
  do not claim}), and the fused expert-MLP Triton kernel does not currently
  compile. Every quantitative statement in this paper appears in
  Section~\ref{sec:eval} with its provenance attached.}
  \vspace*{\fill}
  \label{fig:design-overview}
\end{figure}

Figure~\ref{fig:design-overview} shows the runtime's structure end to end.
The model above yields the design directly. Concurrency helps when experts are
individually too small to fill the device, and hurts when they are not---in the
latter case pooling buys no occupancy while still paying $\gamma$. A fixed
policy must therefore be wrong in one regime or the other.

Nexus evaluates both options at dispatch time. After routing, the token
histogram $\{n_i\}$ is known, and the cost model is $O(N)$ arithmetic over it:
a few hundred floating-point operations against a layer costing hundreds of
microseconds. The scheduler estimates both strategies and takes the cheaper.

\begin{algorithm}[h]
\caption{Nexus dispatch}
\begin{algorithmic}[1]
  \State $\{n_i\} \gets$ token counts from the router (device-side, no sync)
  \State $\hat{T}_{\text{seq}} \gets$ Eq.~\eqref{eq:seq}, sync-free variant
  \State $\hat{T}_{\text{con}} \gets$ pooled-occupancy estimate over $\Sigma$ streams
  \If{$\hat{T}_{\text{seq}} \le \hat{T}_{\text{con}}$}
    \State dispatch experts sequentially on one stream
  \Else
    \State assign experts to $\Sigma$ streams, largest first
  \EndIf
  \State replay CUDA graphs for experts whose shape has stabilised
\end{algorithmic}
\end{algorithm}

\begin{figure}[p]
  \centering
  \vspace*{\fill}
  \makebox[0pt][c]{\includegraphics[width=\designwidth]{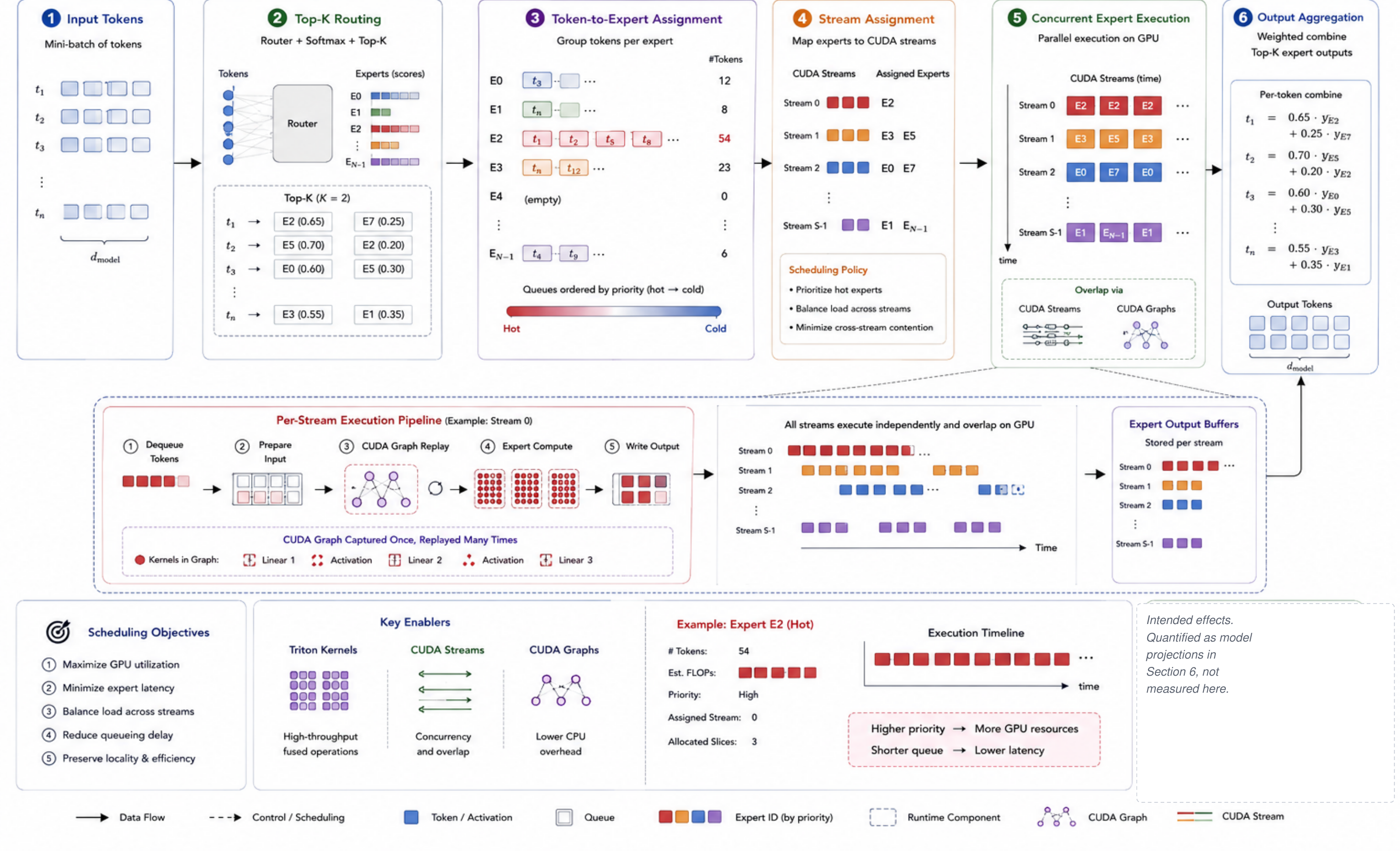}}
  \caption{\textsc{design}. Dispatch path for one micro-batch: top-$k$ routing,
  grouping tokens per expert, assignment of experts to streams, concurrent
  execution, and weighted combination. The per-stream pipeline inset shows
  where CUDA-graph replay substitutes for a fresh launch sequence---the step
  that Section~\ref{sec:eval} finds accounts for most of the projected gain.
  Token counts and stream indices in the figure are illustrative.}
  \vspace*{\fill}
  \label{fig:design-dispatch}
\end{figure}

Figure~\ref{fig:design-dispatch} traces the resulting dispatch path for a
single micro-batch. Three implementation points follow from
Section~\ref{sec:measure}:

\paragraph{Device-side control flow.} The histogram is computed on device and
never read by the host. Empty experts are handled by producing a zero-length
gather rather than by branching on a device value. This removes the two
synchronisations per expert.

\paragraph{Graph capture keyed on shape.} CUDA graphs require fixed shapes, but
$n_i$ varies per batch. We capture per expert once its token count has been
stable for several invocations, and pad to a bucketed capacity so a captured
graph remains valid across small fluctuations. Experts whose counts remain
unstable fall back to ordinary launches.

\begin{figure}[p]
  \centering
  \vspace*{\fill}
  \makebox[0pt][c]{\includegraphics[width=\designwidth]{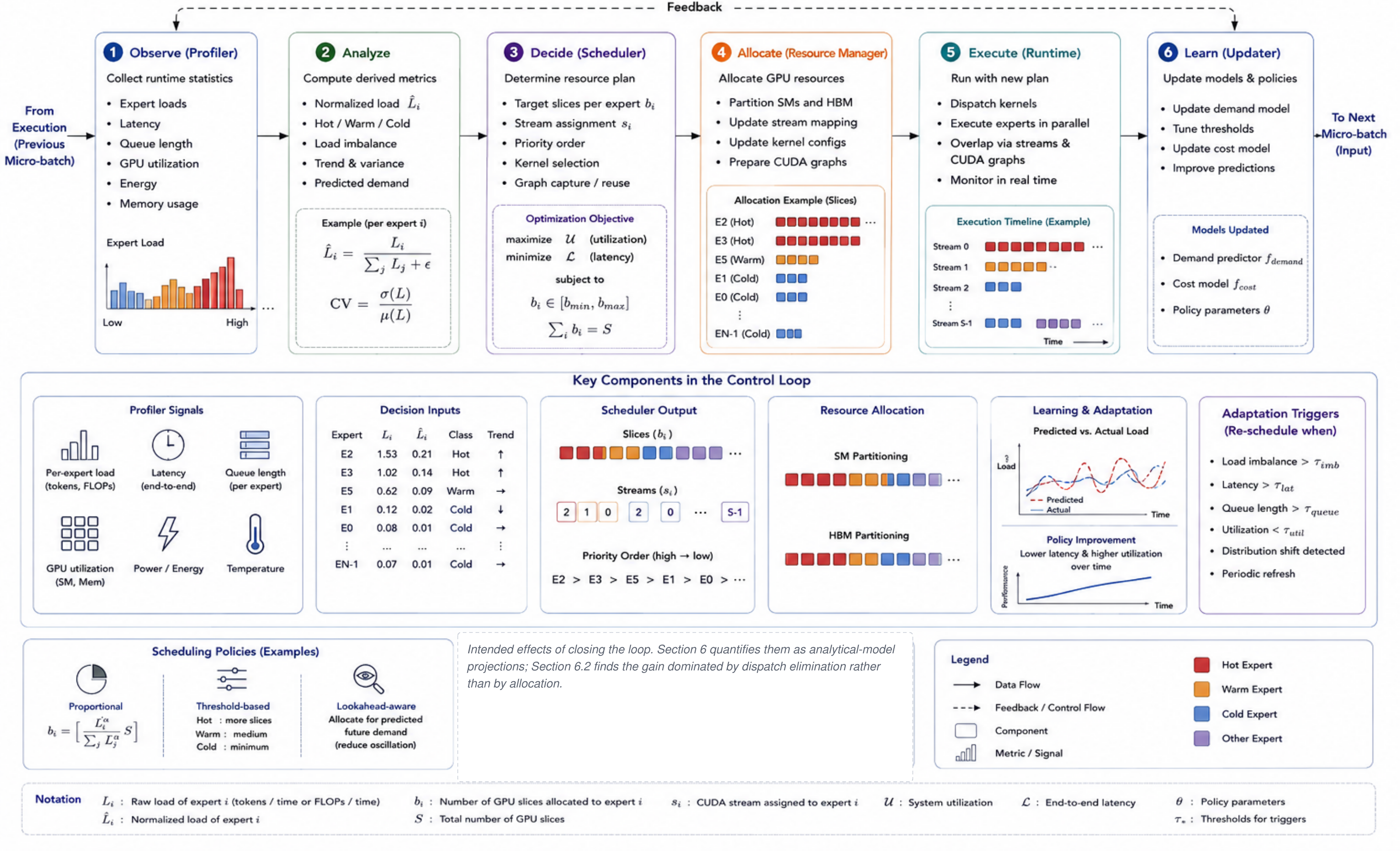}}
  \caption{\textsc{design}. The scheduling decision as a closed loop across
  micro-batches: observe, analyse, decide, allocate, execute, update. The
  quantities in the profiler and decision-input panels are the same ones
  measured in Section~\ref{sec:measure}; the thresholds and the allocation
  objective are design parameters, and Section~\ref{sec:eval-skew} reports that
  the load-proportional allocation this loop performs contributes far less than
  the elimination of per-expert dispatch.}
  \vspace*{\fill}
  \label{fig:design-loop}
\end{figure}

Across micro-batches these steps form a closed loop
(Figure~\ref{fig:design-loop}): each batch's measurements set the next
batch's dispatch decision.

\paragraph{Stream assignment.} Experts are assigned largest-first across
$\Sigma$ streams to balance round duration, since a round costs as much as its
longest member.

\paragraph{What we do not claim.} The prototype's slice manager assigns integer
identifiers to experts; it does not partition streaming multiprocessors.
Software cannot restrict a kernel to a subset of SMs through the ordinary
launch path---that requires MIG, which partitions at a much coarser granularity
and cannot be reconfigured per batch, or CUDA green contexts. We therefore do
not claim SM-level partitioning, and Section~\ref{sec:eval-skew} shows that
utilisation-proportional allocation would in any case contribute little.

\section{Projected evaluation}
\label{sec:eval}

\emph{Every number in this section is a model projection, not a measurement.}

We evaluate three layer shapes: the prototype's own default configuration
($d{=}512$, $h{=}1024$, $N{=}8$, $k{=}2$), a Switch-Base-shaped layer
($d{=}768$, $h{=}3072$, $N{=}128$, $k{=}1$)~\cite{fedus2022switch}, and a
Mixtral-shaped layer ($d{=}4096$, $h{=}14336$, $N{=}8$,
$k{=}2$)~\cite{jiang2024mixtral}. Token counts are distributed with a Zipf-like
skew matching the measured max/mean of Section~\ref{sec:routing}.

\subsection{Expert granularity governs the outcome}

\begin{figure}[t]
  \centering
  \includegraphics[width=\textwidth]{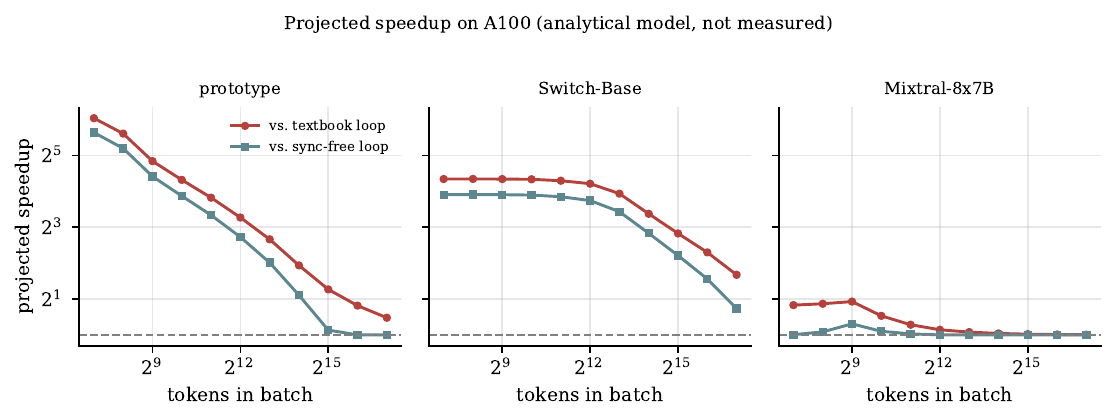}
  \caption{\modelled{}. Projected speedup on A100 against both baselines. The
  three panels differ by orders of magnitude, and the reason is expert
  granularity rather than sparsity.}
  \label{fig:scaling}
\end{figure}

Figure~\ref{fig:scaling} is the paper's central result, and it is not the result
we expected.

For the \textbf{Mixtral-shaped} layer, projected speedup is $1.0$--$1.9\times$
and falls to $1.00\times$ beyond $4096$ tokens. With $h = 14336$, a single
expert's GEMM already produces enough tiles to fill an A100; there is no idle
capacity for concurrency to exploit. For models of this shape the entire premise
of expert-level concurrency is close to vacuous.

For the \textbf{Switch-Base-shaped} layer, projected speedup is
$3.2$--$20.4\times$. With $128$ narrow experts the baseline pays roughly
$1{,}790$ launches and $256$ synchronisations per layer, and each expert's GEMM
occupies a small fraction of the device.

The dividing variable is neither the number of experts nor the sparsity ratio
but $h$, the expert inner width, which determines how many tiles one expert
produces. This suggests a design guideline that is independent of our system:
\emph{if an MoE layer is to be executed with per-expert dispatch, expert width
should be chosen with the target device's SM count in mind.}

\begin{table}[t]
  \centering
  \small
  \input{tables/scaling}
  \caption{\modelled{}. A100, prototype configuration. TB = textbook loop,
  SF = sync-free loop. ``Mode'' is the strategy Nexus selected. The policy
  switches to sequential dispatch at $32{,}768$ tokens, the point beyond which
  concurrency would lose.}
  \label{tab:scaling}
\end{table}

Table~\ref{tab:scaling} shows the crossover explicitly. From $32{,}768$ tokens
onward the adaptive policy declines concurrency and dispatches sequentially. It
keeps CUDA-graph replay, so it still leads the sync-free baseline by
$1.10\times$ at that point, converging to it ($1.00\times$) once the layer is
fully device-bound at $65{,}536$ tokens and above. Unconditional concurrency at
the crossover would have been $1.9\%$ slower than the sequential fallback. This
is the case for making the policy adaptive rather than fixed.

\subsection{Where the gain actually comes from}

\begin{table}[t]
  \centering
  \input{tables/ablation}
  \caption{\modelled{}. Projected time in ms, A100, prototype configuration,
  each mechanism added cumulatively.}
  \label{tab:ablation}
\end{table}

\begin{figure}[t]
  \centering
  \includegraphics[width=\textwidth]{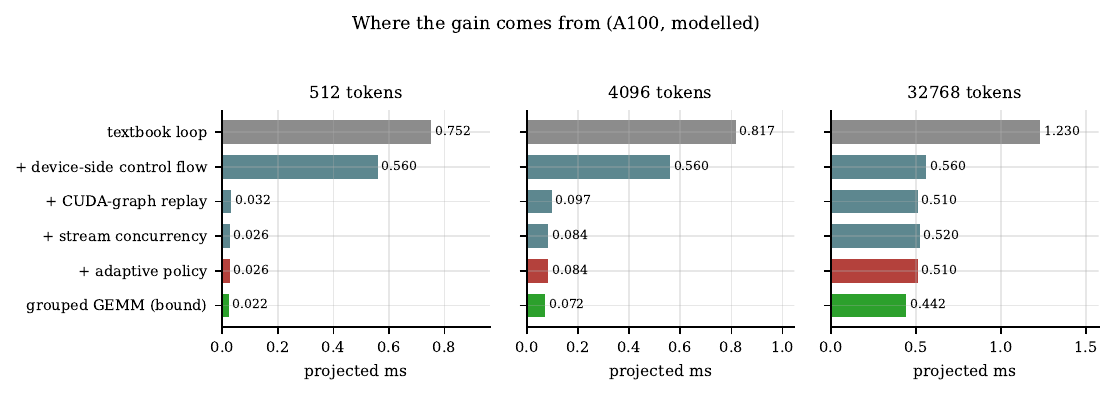}
  \caption{\modelled{}. Contribution of each mechanism. The large step is
  CUDA-graph replay; concurrency adds comparatively little.}
  \label{fig:ablation}
\end{figure}

Table~\ref{tab:ablation} and Figure~\ref{fig:ablation} decompose the projected
gain, and the decomposition is lopsided. At $512$ tokens, removing host synchronisation takes the layer from
$0.752$ to $0.560$\,ms; CUDA-graph replay then takes it from $0.560$ to
$0.032$\,ms---a $17.3\times$ step. Stream concurrency, the mechanism this
system is nominally about, contributes the remaining $0.032 \to 0.026$\,ms, a
factor of $1.23$.

\emph{Most of the projected benefit is the elimination of host-side dispatch,
not the exploitation of parallelism.} At $32{,}768$ tokens the pattern is
starker still: concurrency makes things worse ($0.510 \to 0.520$\,ms) and the
adaptive policy's contribution is precisely to decline it.

This reorders the engineering priorities implied by the system's original
framing. Eliminating synchronisation and capturing graphs are simple, robust and
account for nearly all the projected gain. Stream orchestration and
utilisation-proportional resource allocation are the complicated parts, and
contribute least.

\subsection{Routing skew has little effect}
\label{sec:eval-skew}

We swept the load distribution from uniform to max/mean $= 3.93$, matching and
exceeding the measured skew of Section~\ref{sec:routing}. At $1024$ tokens
projected speedup moves from $19.9\times$ to $27.4\times$; at $8192$ tokens it
moves from $6.6\times$ to $5.9\times$---non-monotonically, and by less than the
sensitivity to $\lambda$ over a plausible range.

The reason is visible in Eq.~\eqref{eq:seq}: the dominant dispatch term scales
with the \emph{number of active experts}, not with how tokens are distributed
among them. Redistributing a fixed token budget changes $t_i$ but leaves
$|\mathcal{A}|$ and hence $q\lambda|\mathcal{A}|$ untouched.

This is a negative result for the premise the prototype was built on. Allocating
resources in proportion to expert utilisation targets a term the model says is
not the bottleneck. Load balancing remains valuable for model
quality~\cite{fedus2022switch,zoph2022stmoe}, and matters greatly for
\emph{multi-device} MoE where imbalance creates stragglers across an all-to-all
boundary~\cite{he2022fastermoe,hwang2023tutel}---but on a single device, under
this model, it is not where the time goes.

\subsection{Sensitivity}
\label{sec:eval-sens}

\begin{figure}[t]
  \centering
  \includegraphics[width=\textwidth]{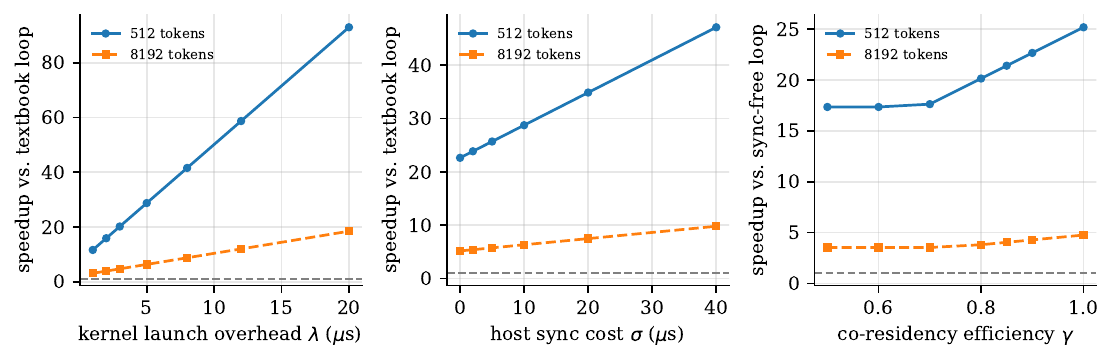}
  \caption{\modelled{}. Sensitivity to the three parameters we could not
  measure. Conclusions that survive only one setting are not conclusions.}
  \label{fig:sensitivity}
\end{figure}

Figure~\ref{fig:sensitivity} sweeps the unmeasured parameters.

Projected speedup is close to linear in the launch cost $\lambda$: at $512$
tokens it ranges from $11.6\times$ at $\lambda = 1\,\mu$s to $92.9\times$ at
$\lambda = 20\,\mu$s. This is the model's largest sensitivity and its most
important caveat---the headline figure is substantially a statement about host
overhead, and it is the parameter most in need of hardware calibration.

Sensitivity to synchronisation cost $\sigma$ is milder ($22.6\times$ to
$47.1\times$ over $0$--$40\,\mu$s at $512$ tokens); note that even at
$\sigma = 0$ a large gain remains, so the result does not rest on the
synchronisation argument alone.

Sensitivity to co-residency efficiency $\gamma$ is mildest of all: over
$\gamma \in [0.5, 1.0]$ the projected speedup against the sync-free baseline
moves only from $17.4\times$ to $25.2\times$ at $512$ tokens, and from
$3.5\times$ to $4.8\times$ at $8192$. The qualitative conclusions are robust to
this parameter even though we could not measure it.

\subsection{Energy}

\begin{figure}[t]
  \centering
  \includegraphics[width=0.52\textwidth]{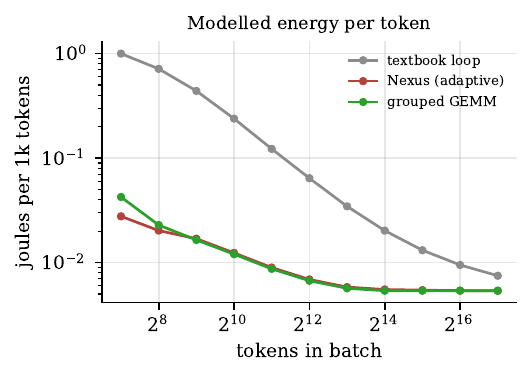}
  \caption{\modelled{}. Projected joules per thousand tokens, A100. The
  improvement comes from finishing sooner, not from drawing less power.}
  \label{fig:energy}
\end{figure}

Figure~\ref{fig:energy} shows projected energy per token. Improvement tracks
time, discounted by rising occupancy: shorter execution at higher utilisation
draws more instantaneous power, so joules fall by less than the speedup factor.
We stress that this follows from the model's power assumptions and is not an
NVML measurement; the prototype contains NVML instrumentation, but it has never
been run against a device.

\section{Threats to validity}
\label{sec:threats}

\paragraph{No hardware validation.} This is the principal limitation and it is
not a small one. The model could be wrong in ways no amount of internal
consistency would reveal. Plausible failure modes: CUDA may serialise kernels
we assume are co-resident, particularly under memory pressure; $\lambda$ on real
systems may differ substantially from $5\,\mu$s; graph capture may fail more
often than assumed when token counts fluctuate; and our co-residency model
ignores L2 thrashing between concurrent experts, which would make $\gamma$
workload-dependent rather than constant.

\paragraph{The model omits real costs.} We model the two expert GEMMs and charge
dispatch for the remaining twelve operators, but we do not model gather/scatter
bandwidth, router computation, or the memory-allocator behaviour of variable
shapes. All three would reduce projected speedups.

\paragraph{Routing skew is synthetic.} Section~\ref{sec:routing} uses Gaussian
mixtures, not text. Real routing distributions differ, and skew varies across
layers and training stages. We regard the measured statistics as a plausible
range rather than as ground truth.

\paragraph{The baseline is eager PyTorch.} Production MoE systems already use
grouped GEMM kernels~\cite{gale2023megablocks} or fused
implementations~\cite{hwang2023tutel}. Our grouped-GEMM bound shows those remain
faster than what we propose in every configuration tested. The contribution is a
drop-in improvement for eager per-expert dispatch, which remains common in
research code, not a replacement for fused kernels.

\paragraph{Single device only.} We model one GPU. The dominant cost in
large-scale MoE training is all-to-all
communication~\cite{lepikhin2021gshard,he2022fastermoe}, which we do not address.

\section{Validating this work}
\label{sec:validation}

We state the falsification procedure explicitly, because a modelling paper that
does not is of limited use.

The artifact includes a benchmark harness that emits the same JSON schema as the
model. Running it on any CUDA device with compute capability $\geq 7.0$
(a T4 on a free Colab tier suffices) produces measured counterparts to
Tables~\ref{tab:scaling} and~\ref{tab:ablation}. The specific predictions to
test, in descending order of importance:

\begin{enumerate}
  \item \textbf{Launch cost dominates at small batch.} A profiler should show
        the textbook loop dispatch-bound below roughly $10^4$ tokens for narrow
        experts. If it is device-bound there, the model's central claim fails.
  \item \textbf{CUDA graphs dominate the ablation.} Graph replay alone should
        recover most of the gain, with stream concurrency contributing under
        $1.3\times$ on top. This is the most surprising projection and the most
        valuable to check.
  \item \textbf{The crossover exists.} There should be a token count beyond
        which concurrent dispatch is slower than sequential. Its location
        calibrates $\gamma$.
  \item \textbf{Granularity, not sparsity.} A Mixtral-shaped layer should show
        near-unity speedup while a Switch-shaped layer shows a large one.
\end{enumerate}

Measuring $\lambda$ and $\sigma$ on the target system and re-running the sweep
would convert most of this paper's projections into predictions with calibrated
constants. We would welcome such a validation, including one that refutes us.

\section{Related work}

\paragraph{MoE architectures.} Conditional computation via sparsely-gated
experts was introduced by Shazeer et al.~\cite{shazeer2017} and scaled by
GShard~\cite{lepikhin2021gshard} and Switch
Transformer~\cite{fedus2022switch}, which established top-1 routing and the
auxiliary balance loss we measure in Section~\ref{sec:routing}. Expert-choice
routing~\cite{zhou2022expertchoice} inverts the assignment to bound load per
expert by construction. ST-MoE~\cite{zoph2022stmoe} studies stability and
transfer. Mixtral~\cite{jiang2024mixtral} is representative of the
few-wide-experts regime our model finds least amenable to expert-level
concurrency.

\paragraph{MoE systems.} FasterMoE~\cite{he2022fastermoe} models and optimises
distributed MoE training, with a performance model for the all-to-all path.
Tutel~\cite{hwang2023tutel} provides adaptive parallelism switching and
optimised kernels. DeepSpeed-MoE~\cite{rajbhandari2022deepspeedmoe} targets
inference at scale. MegaBlocks~\cite{gale2023megablocks} reformulates MoE
computation as block-sparse matrix multiplication, avoiding per-expert dispatch
entirely; our grouped-GEMM bound is an idealisation of this approach and we
report it as an upper bound rather than treating our design as superior to it.

Relative to this literature our contribution is narrow and complementary: we
measure the dispatch path of the naive single-GPU implementation, model it
explicitly, and report which of its inefficiencies actually matter. Where prior
systems work optimises the distributed path, we characterise the single-device
one, and we arrive at a partly negative conclusion about the value of
utilisation-proportional resource allocation.

\paragraph{Performance modelling.} The roofline model~\cite{williams2009roofline}
underlies our per-GEMM bound. Wave and tile quantization are documented in
NVIDIA's performance guidance~\cite{nvidiaperf}. Triton~\cite{tillet2019triton}
and CUDA graphs~\cite{nvidiagraphs} provide the kernel and dispatch mechanisms
the design relies on.

\section{Conclusion}

We set out to understand why single-GPU MoE layers underuse the device, and
found that the conventional answer---load imbalance---is not the main one. The
measured dispatch path issues about fourteen kernel launches and two host
synchronisations per active expert, and under our cost model that host-side cost,
not the distribution of tokens among experts, dominates in the regimes where
MoE layers are slowest.

That finding leads to a design whose most valuable components are its simplest:
keep control flow on the device, and replay captured graphs. Stream concurrency
helps only when experts are individually too narrow to fill the GPU, and hurts
when they are not, so we make the choice adaptive. Utilisation-proportional
resource allocation, the premise the underlying prototype was built on, targets a
term our model says is not the bottleneck.

We report these results as projections. They rest on a model whose assumptions we
have tried to state plainly and whose free parameters we have swept rather than
fixed. The measured components---launch counts, synchronisation counts, routing
statistics, and the correctness defect we found and repaired---stand on their
own. The projections do not, and we have described exactly what would confirm or
refute them.

\paragraph{Availability.} The artifact---the cost model, the measurement harness,
the correctness check, and the scripts that regenerate every figure and table in
this paper---is available at
\begin{center}
\url{https://github.com/Esmail-ibraheem/Nexus}
\end{center}

\section*{Acknowledgements}
The author thanks the Faculty of Computer Science and Mathematics at the
University of Passau. No GPU resources were used in the preparation of this
work; this is a limitation, and is documented as such throughout.


\end{document}

%% file: tables/kernels.tex
\begin{tabular}{rrrrrr}
\toprule
Experts & ATen ops & Kernels & Syncs & Kernels/expert & Syncs/expert \\
\midrule
4 & 83 & 62 & 8 & 14.25 & 2.0 \\
8 & 159 & 118 & 16 & 14.12 & 2.0 \\
16 & 311 & 230 & 32 & 14.06 & 2.0 \\
32 & 615 & 454 & 64 & 14.03 & 2.0 \\
\bottomrule
\end{tabular}

%% file: tables/routing.tex
\begin{tabular}{lrrrr}
\toprule
Scenario & max/mean & CV & Gini & Empty experts \\
\midrule
isotropic & 1.10 & 0.05 & 0.030 & 0.0 \\
clustered-untrained & 2.53 & 0.76 & 0.427 & 0.3 \\
clustered-trained & 3.86 & 1.17 & 0.605 & 3.3 \\
clustered-trained-balanced & 2.54 & 0.66 & 0.336 & 2.3 \\
degenerate & 7.90 & 2.43 & 0.861 & 8.7 \\
\bottomrule
\end{tabular}

%% file: tables/scaling.tex
\begin{tabular}{rrrrrrrl}
\toprule
& \multicolumn{4}{c}{Projected time (ms)} & \multicolumn{2}{c}{Speedup} & \\
\cmidrule(lr){2-5}\cmidrule(lr){6-7}
Tokens & Textbook & Sync-free & Nexus & Grouped & vs. TB & vs. SF & Mode \\
\midrule
256 & 0.745 & 0.560 & 0.015 & 0.015 & 48.97 & 36.81 & concurrent \\
1024 & 0.765 & 0.560 & 0.038 & 0.032 & 20.02 & 14.67 & concurrent \\
4096 & 0.817 & 0.560 & 0.084 & 0.072 & 9.67 & 6.63 & concurrent \\
16384 & 0.996 & 0.560 & 0.260 & 0.221 & 3.83 & 2.15 & concurrent \\
32768 & 1.230 & 0.560 & 0.510 & 0.442 & 2.41 & 1.10 & sequential \\
65536 & 1.667 & 0.947 & 0.947 & 0.886 & 1.76 & 1.00 & sequential \\
131072 & 2.551 & 1.831 & 1.831 & 1.764 & 1.39 & 1.00 & sequential \\
\bottomrule
\end{tabular}

%% file: tables/ablation.tex
\begin{tabular}{lrrr}
\toprule
Configuration & 512 tok & 4096 tok & 32768 tok \\
\midrule
Textbook expert loop & 0.752 & 0.817 & 1.230 \\
\quad + device-side control flow & 0.560 & 0.560 & 0.560 \\
\quad + CUDA-graph replay & 0.032 & 0.097 & 0.510 \\
\quad + stream concurrency & 0.026 & 0.084 & 0.520 \\
\quad + adaptive policy & 0.026 & 0.084 & 0.510 \\
Grouped GEMM (upper bound) & 0.022 & 0.072 & 0.442 \\
\bottomrule
\end{tabular}

%% file: nexus_moe.bbl
\begin{thebibliography}{99}

\bibitem{shazeer2017}
N.~Shazeer, A.~Mirhoseini, K.~Maziarz, A.~Davis, Q.~Le, G.~Hinton, and J.~Dean.
\newblock Outrageously Large Neural Networks: The Sparsely-Gated
  Mixture-of-Experts Layer.
\newblock In \emph{ICLR}, 2017. arXiv:1701.06538.

\bibitem{lepikhin2021gshard}
D.~Lepikhin, H.~Lee, Y.~Xu, D.~Chen, O.~Firat, Y.~Huang, M.~Krikun, N.~Shazeer,
  and Z.~Chen.
\newblock GShard: Scaling Giant Models with Conditional Computation and
  Automatic Sharding.
\newblock In \emph{ICLR}, 2021. arXiv:2006.16668.

\bibitem{fedus2022switch}
W.~Fedus, B.~Zoph, and N.~Shazeer.
\newblock Switch Transformers: Scaling to Trillion Parameter Models with Simple
  and Efficient Sparsity.
\newblock \emph{Journal of Machine Learning Research}, 23(120):1--39, 2022.
  arXiv:2101.03961.

\bibitem{zoph2022stmoe}
B.~Zoph, I.~Bello, S.~Kumar, N.~Du, Y.~Huang, J.~Dean, N.~Shazeer, and W.~Fedus.
\newblock ST-MoE: Designing Stable and Transferable Sparse Expert Models.
\newblock arXiv:2202.08906, 2022.

\bibitem{zhou2022expertchoice}
Y.~Zhou, T.~Lei, H.~Liu, N.~Du, Y.~Huang, V.~Zhao, A.~Dai, Z.~Chen, Q.~Le, and
  J.~Laudon.
\newblock Mixture-of-Experts with Expert Choice Routing.
\newblock In \emph{NeurIPS}, 2022. arXiv:2202.09368.

\bibitem{jiang2024mixtral}
A.~Q. Jiang, A.~Sablayrolles, A.~Roux, et~al.
\newblock Mixtral of Experts.
\newblock arXiv:2401.04088, 2024.

\bibitem{he2022fastermoe}
J.~He, J.~Zhai, T.~Antunes, H.~Wang, F.~Luo, S.~Shi, and Q.~Li.
\newblock FasterMoE: Modeling and Optimizing Training of Large-Scale Dynamic
  Pre-Trained Models.
\newblock In \emph{PPoPP}, pages 120--134, 2022.

\bibitem{hwang2023tutel}
C.~Hwang, W.~Cui, Y.~Xiong, Z.~Yang, Z.~Liu, H.~Hu, Z.~Wang, R.~Salas, J.~Jose,
  P.~Ram, J.~Chau, P.~Cheng, F.~Yang, M.~Yang, and Y.~Xiong.
\newblock Tutel: Adaptive Mixture-of-Experts at Scale.
\newblock In \emph{MLSys}, 2023. arXiv:2206.03382.

\bibitem{rajbhandari2022deepspeedmoe}
S.~Rajbhandari, C.~Li, Z.~Yao, M.~Zhang, R.~Y. Aminabadi, A.~A. Awan, J.~Rasley,
  and Y.~He.
\newblock DeepSpeed-MoE: Advancing Mixture-of-Experts Inference and Training to
  Power Next-Generation AI Scale.
\newblock In \emph{ICML}, 2022. arXiv:2201.05596.

\bibitem{gale2023megablocks}
T.~Gale, D.~Narayanan, C.~Young, and M.~Zaharia.
\newblock MegaBlocks: Efficient Sparse Training with Mixture-of-Experts.
\newblock In \emph{MLSys}, 2023. arXiv:2211.15841.

\bibitem{tillet2019triton}
P.~Tillet, H.~T. Kung, and D.~Cox.
\newblock Triton: An Intermediate Language and Compiler for Tiled Neural Network
  Computations.
\newblock In \emph{MAPL @ PLDI}, pages 10--19, 2019.

\bibitem{paszke2019pytorch}
A.~Paszke, S.~Gross, F.~Massa, et~al.
\newblock PyTorch: An Imperative Style, High-Performance Deep Learning Library.
\newblock In \emph{NeurIPS}, 2019.

\bibitem{williams2009roofline}
S.~Williams, A.~Waterman, and D.~Patterson.
\newblock Roofline: An Insightful Visual Performance Model for Multicore
  Architectures.
\newblock \emph{Communications of the ACM}, 52(4):65--76, 2009.

\bibitem{nvidiaa100}
NVIDIA Corporation.
\newblock NVIDIA A100 Tensor Core GPU Architecture.
\newblock Whitepaper v1.0, 2020.

\bibitem{nvidiah100}
NVIDIA Corporation.
\newblock NVIDIA H100 Tensor Core GPU Architecture.
\newblock Whitepaper v1.04, 2022.

\bibitem{nvidiat4}
NVIDIA Corporation.
\newblock NVIDIA Turing GPU Architecture.
\newblock Whitepaper WP-09183-001\_v01, 2018.

\bibitem{nvidiaperf}
NVIDIA Corporation.
\newblock Deep Learning Performance Documentation: Matrix Multiplication
  Background and GPU Performance Background.
\newblock NVIDIA Developer Documentation, accessed 2026.

\bibitem{nvidiagraphs}
NVIDIA Corporation.
\newblock CUDA C++ Programming Guide: CUDA Graphs.
\newblock NVIDIA Developer Documentation, accessed 2026.

\end{thebibliography}
